\documentclass[journal,10pt]{IEEEtran}
\usepackage[T1]{fontenc}
\usepackage{amsmath,amssymb,graphicx,booktabs}
\usepackage[hidelinks]{hyperref}
\usepackage{cite}
\usepackage{microtype}
\newcommand{\rs}{R_{\square}}
\newcommand{\reff}{\rho_{\mathrm{eff}}}
\newcommand{\kb}{k_{\mathrm B}}
\newcommand{\dc}{d_{\mathrm c}}
\newcommand{\dref}{d_{\mathrm{ref}}}
\newcommand{\sfun}{\mathcal{S}_{\beta}}
\begin{document}
\title{Exponential Thickness Scaling of Electrical Transport Under Extreme Confinement: Implications for Ultrathin MoSi Devices}
\author{Alessio~Zaccone%
\thanks{A. Zaccone is with the Department of Physics ``A. Pontremoli'', University of Milan, 20133 Milan, Italy, and the Institute for Theoretical Physics, University of G\"ottingen, 37077 G\"ottingen, Germany (e-mail: alessio.zaccone@unimi.it).}}
\maketitle
\begin{abstract}
Electrical transport in ultrathin films is commonly discussed in terms of geometrical thickness scaling and surface scattering. At nanometric thicknesses, however, quantum confinement can modify the available electronic states and produce a much steeper increase of resistance. We examine whether the exponential form $\exp(C/\sqrt d)$, originally proposed for confined semiconductor transport, describes the pronounced resistance upturn reported for amorphous molybdenum silicide (MoSi) films. We first show how reciprocal-space state counting generates an energy scale proportional to $d^{-1/2}$, and clarify the additional transport assumptions required to obtain an exponential resistivity law. We then reanalyze published room-temperature sheet-resistance measurements for MoSi films on three substrates. A common smooth-crossover fit gives $C=6.17\,\mathrm{nm}^{1/2}$ and $d_{\mathrm c}=1.66\,\mathrm{nm}$, and improves substantially upon geometrical and single-power-law descriptions. An alternative exponential crossover in $1/d$ provides a nearly equivalent fit, identifying the measurements needed to distinguish the two thickness dependences. Finally, we derive the excess sheet-resistance factor and the local thickness-sensitivity exponent, providing quantitative observables for ultrathin-device design and direct experimental tests of confinement-related transport scaling.
\end{abstract}
\begin{IEEEkeywords}
Quantum confinement, electrical transport, sheet resistance, ultrathin films, molybdenum silicide, superconducting nanowire devices.
\end{IEEEkeywords}

\section{Introduction}
\IEEEPARstart{T}{he} electrical properties of a conducting film are expected to change as the film becomes thinner. Even in the absence of any change in the intrinsic resistivity $\rho$, a laterally continuous film has sheet resistance $\rs=\rho/d$, where $d$ is its thickness. Additional thickness dependence is conventionally attributed to electron scattering from surfaces, interfaces, and grain boundaries, as described by the Fuchs--Sondheimer and Mayadas--Shatzkes approaches \cite{Fuchs,Sondheimer,Mayadas}. At thicknesses of a few nanometers, however, the reduction of the available electronic phase space can introduce an additional mechanism that is not contained in those classical scattering descriptions.

A reciprocal-space theory of electronic quantum confinement leads to a characteristic energy dependence proportional to $d^{-1/2}$ \cite{ZacconePRM,ZacconeReview}. When this energy scale controls thermally activated carrier populations, the resulting resistivity acquires the exponential form $\rho(d)\propto\exp(C/\sqrt d)$. Comparisons with doped-Si thin films have provided an initial test of this dependence \cite{MacHale,ZacconePRM}. An especially rapid increase in resistance is also observed in single-crystalline Au nanoconstrictions \cite{Yang}, although their near-ballistic transport regime must be distinguished from activated semiconductor conduction. A similar functional thickness dependence, if observed in different materials, does not by itself establish identical microscopic transport mechanisms.

The recently reported resistance of amorphous molybdenum silicide (Mo$_{50}$Si$_{50}$, hereafter MoSi) films \cite{Leha,Zraichenko} offers an interesting further test. Their nominal thickness extends to approximately $1\,\mathrm{nm}$, and their room-temperature sheet resistance increases far more rapidly than $1/d$ in the thinnest samples. MoSi is also relevant to superconducting nanowire single-photon detectors, for which reproducible control of film thickness and normal-state sheet resistance is important. In this work we (i) separate the confinement prediction for electronic energies from the assumptions required for a transport law, (ii) compare competing thickness dependences using the same MoSi measurements, and (iii) derive experimentally accessible quantities that quantify the resistance penalty and its sensitivity to thickness. The central question is whether the observed upturn is consistent with an exponential confinement scaling, and how this hypothesis can be tested more decisively.

\section{Quantum-Confinement Framework}
\subsection{State counting and the characteristic energy scale}
In the reciprocal-space model developed in Refs.~\cite{ZacconePRM,ZacconeReview}, a plane-wave component travelling at an angle $\theta$ to the film normal is subject to a confinement condition $\lambda\leq d/|\cos\theta|$. Using $k=2\pi/\lambda$ and $k_z=k\cos\theta$, the accessible states satisfy
\begin{equation}
 k^2\geq\frac{2\pi}{d}|k_z|.
 \label{eq:constraint}
\end{equation}
The resulting exclusion of momentum states changes the volume enclosed by the occupied-state boundary. In the strongly reconstructed regime of this geometrical construction, the available reciprocal-space volume is $\mathcal V_k=dk^4/2$. Including the two spin states, the corresponding state-counting density is
\begin{equation}
 n_*=\frac{2\mathcal V_{k_F}}{(2\pi)^3}
     =\frac{d k_F^4}{(2\pi)^3}.
 \label{eq:statecount}
\end{equation}
Here $k_F$ is the Fermi wave number and $n_*$ is the density used to count occupied momentum states; it should not be confused with a thermally activated mobile-carrier concentration. At fixed $n_*$, Eq.~(\ref{eq:statecount}) gives $k_F\propto d^{-1/4}$. For a parabolic electronic dispersion, $\varepsilon_k=\hbar^2k^2/(2m^*)$, it follows that
\begin{equation}
 \varepsilon_F(d)=\frac{A_\mu}{\sqrt d},\qquad
 A_\mu=\frac{\hbar^2}{2m^*}\sqrt{(2\pi)^3 n_*}.
 \label{eq:fermi}
\end{equation}
Here $\varepsilon_F$ is the Fermi energy, $m^*$ is the electronic effective mass, and $A_\mu$ is the corresponding confinement coefficient. Thus, the inverse-square-root dependence arises at the level of the \emph{electronic energy scale}. The corresponding geometrical threshold $d_q=(2\pi/n_*)^{1/3}$ is determined by the idealized state-counting construction. It is distinct from the transport crossover thickness $d_{\mathrm c}$ introduced below. In addition, the continuous-momentum construction and its boundary conditions should not be confused with the discrete subbands of an ideal hard-wall quantum well.

\subsection{From an energy scale to a transport law}
For an intrinsic, nondegenerate semiconductor, the carrier concentration is approximately
\begin{equation*}
 n_i\simeq\sqrt{N_cN_v}\exp[-E_g(d)/(2\kb T)].
\end{equation*}
Here $N_c$ and $N_v$ denote effective band-edge densities of states, $E_g(d)$ is the thickness-dependent gap, $\kb$ is Boltzmann's constant, and $T$ is the absolute temperature. Suppose that confinement changes the activation gap relative to a reference thickness $\dref$ according to
\begin{equation}
 E_g(d)-E_g(\dref)=A_g\big(d^{-1/2}-\dref^{-1/2}\big).
 \label{eq:gap}
\end{equation}
If the variation of the density-of-states and mobility prefactors is comparatively weak, the resistivity ratio becomes
\begin{align}
 \frac{\rho(d)}{\rho(\dref)}&\simeq
 \frac{\mu_{\mathrm{tr}}(\dref)}{\mu_{\mathrm{tr}}(d)}
 \exp\!\left[C\big(d^{-1/2}-\dref^{-1/2}\big)\right],\nonumber\\
 C&=\frac{A_g}{2\kb T},
 \label{eq:activated}
\end{align}
where $\mu_{\mathrm{tr}}$ is the appropriate electron--hole transport-mobility factor. This distinction is essential: Eq.~(\ref{eq:fermi}) establishes the confinement-related energy scale, while Eq.~(\ref{eq:activated}) additionally assumes that this scale enters a carrier activation energy. In particular, $A_g$ is not fixed by state counting alone. Strongly doped semiconductors may require a different carrier-statistics treatment.

Normal-state amorphous MoSi is instead a disordered metallic conductor. Its carriers do not arise from intrinsic thermal excitation across a semiconductor gap, and Eq.~(\ref{eq:activated}) cannot simply be transferred to MoSi as a microscopic derivation. For MoSi, the expression $\reff\propto\exp(C/\sqrt d)$ is a \emph{candidate transport scaling form}. Whether such a dependence results from confinement-modified transmission, localization, interface scattering, film continuity, or a combination of these mechanisms must be determined independently. As an illustration, using a metallic state-counting density $n_*\sim10^{28}$--$10^{29}\,\mathrm m^{-3}$ gives $d_q\sim0.86$--$0.40\,\mathrm{nm}$, whereas the observed MoSi resistance upturn begins nearer $1.5$--$2\,\mathrm{nm}$. These scales should not be identified with one another.

\subsection{A smooth crossover and its normalization}
The measurements indicate an approximately constant-resistivity regime above a few nanometers and a steep upturn below it. To connect these regimes without imposing an artificial discontinuity, we introduce
\begin{align}
 x(d)&=d^{-1/2}-\dc^{-1/2},\\
 \sfun(x)&=\frac{1}{\beta}\ln\!\big(1+e^{\beta x}\big),
 \label{eq:smooth}
\end{align}
with the normalized transport model
\begin{equation}
 \frac{\rho_{\mathrm{eff},s}(d)}{\rho_{\mathrm{ref},s}}
 =\exp\!\left\{C\left[\sfun(x(d))
                  -\sfun(x(\dref))\right]\right\}.
 \label{eq:fit}
\end{equation}
The substrate index $s$ allows for distinct reference resistivities $\rho_{\mathrm{ref},s}=\rho_{\mathrm{eff},s}(\dref)$. We use $\dref=5\,\mathrm{nm}$ and $\rho_{\mathrm{eff},s}(d)=dR_{\square,s}(d)$, with consistent physical units. Equation~(\ref{eq:fit}) therefore passes \emph{exactly} through the measured 5-nm reference on each substrate. The coefficient $C$ and smoothing parameter $\beta$ both have units of $\mathrm{length}^{1/2}$; throughout the analysis, $\beta=20\,\mathrm{nm}^{1/2}$ is fixed, leaving only $C$ and $d_{\mathrm c}$ to be fitted. Far below $d_{\mathrm c}$, Eq.~(\ref{eq:fit}) approaches an exponential proportional to $\exp(C/\sqrt d)$; above the crossover it approaches constant effective resistivity. The smoothing is a practical interpolation, not a separate quantum-mechanical prediction.

For clarity, we call $\reff=d\rs$ an \emph{effective} resistivity: interpreting it as an intrinsic bulk material property requires a laterally continuous, reasonably homogeneous film. In the units used below, $\reff[\mu\Omega\,\mathrm{cm}]=0.1\,d[\mathrm{nm}]\,\rs[\Omega/\square]$.

\section{Comparison With Published Measurements}
\begin{figure*}[t]
\centering
\includegraphics[width=0.92\textwidth]{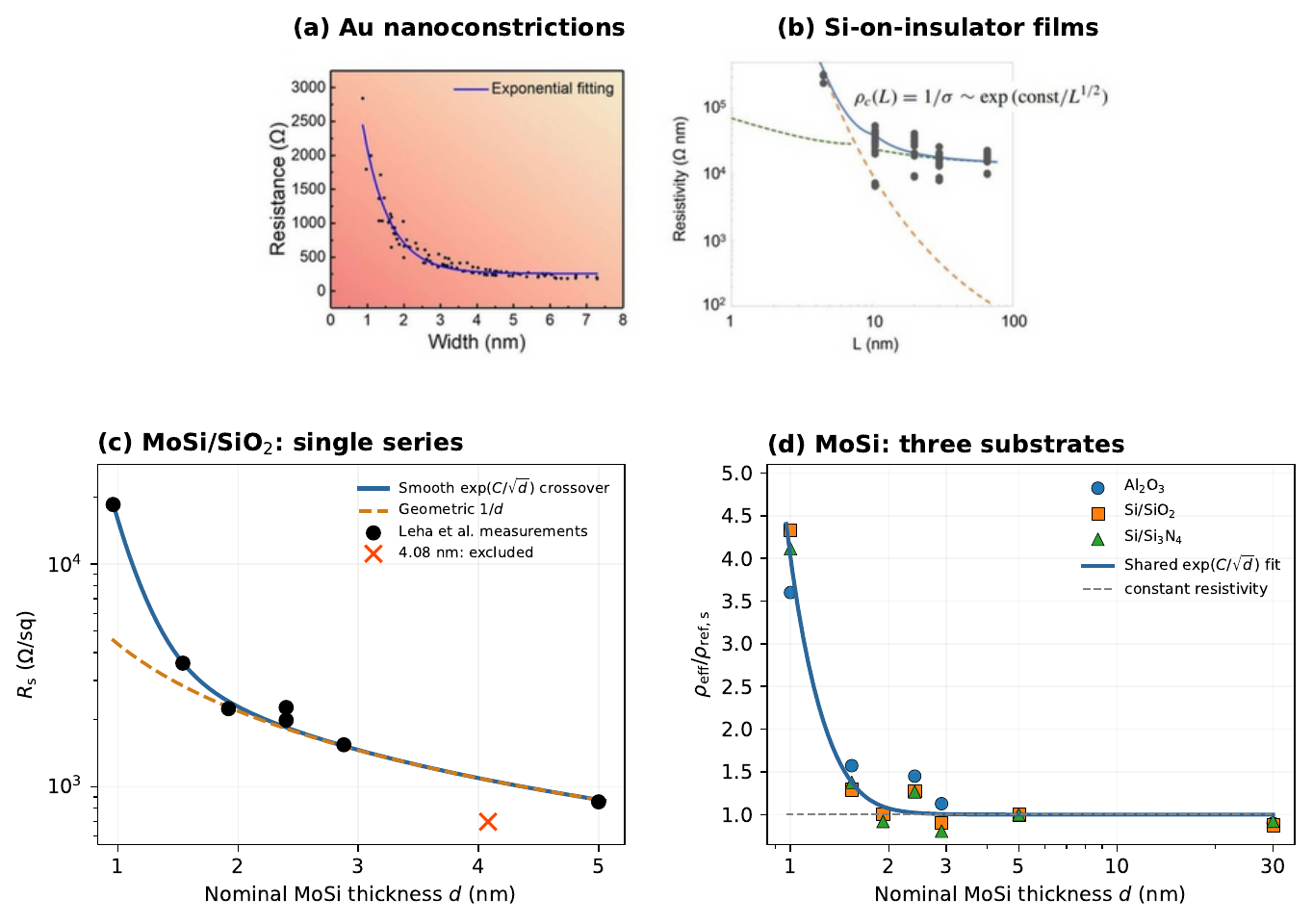}
\caption{Thickness-dependent transport in nanoscale conductors. (a) Single-crystalline Au nanoconstrictions \cite{Yang}. (b) Doped Si films and the confinement-based semiconductor description \cite{MacHale,ZacconePRM}. Panels (a) and (b) are adapted, with attribution, from A. Zaccone, \emph{Advances in Physics: X}, vol. 11, art. 2753373 (2026), Fig.~4, under a Creative Commons Attribution 4.0 license; the Au curve is the original experimental empirical fit. (c) MoSi/SiO$_2$ sheet resistance from Leha \emph{et al.} \cite{Leha} and the previously considered smooth inverse-square-root crossover ($C=6.40\,\mathrm{nm}^{1/2}$, $d_{\mathrm c}=1.56\,\mathrm{nm}$). The 4.08-nm point was excluded from the original authors' power-law analysis and is marked separately. (d) Normalized effective resistivity for three MoSi substrates from Zraichenko \emph{et al.} \cite{Zraichenko} and the shared, reoptimized smooth-crossover fit. The two MoSi reports contain overlapping observations, not independent replications.}
\label{fig:overview}
\end{figure*}

Figure~\ref{fig:overview} puts the MoSi results into the context of earlier Si and Au measurements. The Si-film panel combines transport data and the previously proposed semiconductor confinement analysis; the Au panel reproduces the experimental authors' empirical curve rather than a new fit of $\exp(C/\sqrt d)$. These examples concern different transport regimes and should be compared at the level of functional trends, not represented as one numerical data collapse.

\begin{figure*}[t]
\centering
\includegraphics[width=0.91\textwidth]{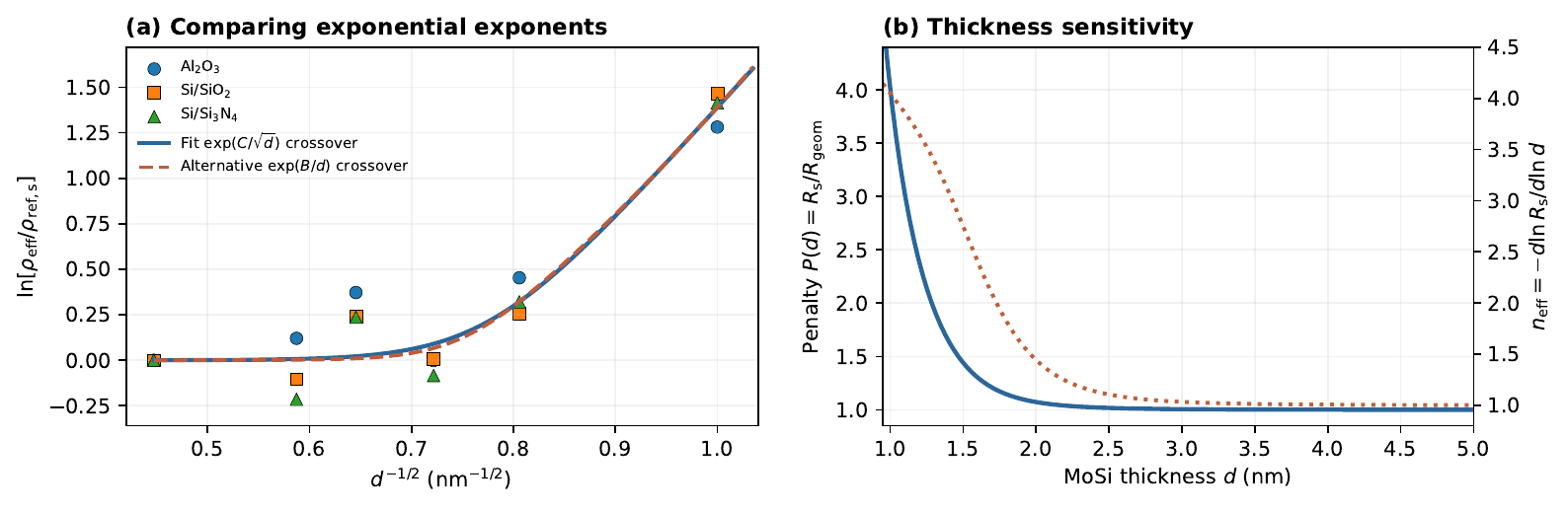}
\caption{Model comparison and device-transport observables. (a) Measured $\ln[\reff/\rho_{\mathrm{ref},s}]$ as a function of $d^{-1/2}$ for the three MoSi substrates, together with smooth $\exp(C/\sqrt d)$ and $\exp(B/d)$ crossover fits. The two fits are nearly indistinguishable over the experimental range. (b) Model-derived excess sheet-resistance factor $P(d)$ (solid curve, left axis) and local exponent $n_{\mathrm{eff}}(d)$ (dotted curve, right axis), using the inverse-square-root fit. The 5-nm reference is normalized exactly; no superconducting device parameters are fitted.}
\label{fig:diagnostic}
\end{figure*}

For the Si/SiO$_2$ series of Leha \emph{et al.} \cite{Leha}, the earlier illustrative crossover used $\rho_0=437\,\mu\Omega\,\mathrm{cm}$, $C=6.40\,\mathrm{nm}^{1/2}$ and $d_{\mathrm c}=1.56\,\mathrm{nm}$. The experimental authors excluded the anomalous 4.08-nm point from their near-inverse-thickness power-law analysis because its actual thickness had not been independently confirmed. A second sample at nominally $2.4\,\mathrm{nm}$ differs from the first by approximately 14\% in sheet resistance. These observations highlight the importance of thickness and sample variability close to the upturn.

For a controlled comparison between scaling forms we use only Table II of Zraichenko \emph{et al.} \cite{Zraichenko}, which reports MoSi films of nominal composition $x\simeq0.5$ on Al$_2$O$_3$, Si/SiO$_2$, and Si/Si$_3$N$_4$. The 5-nm sheet resistances of $908$, $855$, and $864\,\Omega/\square$ correspond \emph{exactly}, through $\reff=d\rs$, to reference effective resistivities of $454$, $427.5$, and $432\,\mu\Omega\,\mathrm{cm}$, respectively. We fit the 15 observations at $d=1.0$, $1.54$, $1.92$, $2.4$, and $2.9\,\mathrm{nm}$ (five thicknesses on each substrate). The three 5-nm points fix the reference values, and the 30-nm observations are shown for context but not fitted. The smallest Si/SiO$_2$ value appears as $0.96\,\mathrm{nm}$ in Ref.~\cite{Leha} and as $1.0\,\mathrm{nm}$ in Ref.~\cite{Zraichenko}; both report $18518\,\Omega/\square$, and we do not count them twice.

Each model is optimized by minimizing the unweighted residual sum $\sum_{i,s}\{\ln[\rho_{\mathrm{eff},s}(d_i)/\rho_{\mathrm{ref},s}]-\ln f(d_i)\}^2$. Equal weights are used because individual resistance and thickness uncertainties have not been specified sufficiently to justify a weighted fit. The shared crossover of Eq.~(\ref{eq:fit}) yields $C=6.17\,\mathrm{nm}^{1/2}$ and $d_{\mathrm c}=1.66\,\mathrm{nm}$. For comparison, we also fit: (i) constant effective resistivity, giving $\rs\propto1/d$; (ii) an excess power $\reff/\rho_{\mathrm{ref}}=(\dref/d)^q$; (iii) an unbroken exponential in $d^{-1/2}$, normalized at $\dref$; (iv) a smooth exponential in $1/d$, constructed by substituting $x(d)=d^{-1}-d_{\mathrm c}^{-1}$ into Eqs.~(\ref{eq:smooth})--(\ref{eq:fit}); and (v) the percolation-like expression $\reff/\rho_{\mathrm{ref}}=[(\dref-d_0)/(d-d_0)]^t$. For the $1/d$ crossover, $\beta=20\,\mathrm{nm}$ is also held fixed. Thus, the comparison is conditional on the specified smoothing conventions.

We quantify agreement by the root-mean-square error (RMSE) of the logarithmic residuals, obtained by dividing the squared-residual sum above by $N=15$ and taking the square root. We also report the small-sample-corrected Akaike information criterion (AICc), which penalizes additional fitted parameters.

\begin{table}[t]
\caption{Comparison of unweighted fits to the same $N=15$ MoSi observations ($1\leq d<5\,\mathrm{nm}$), using the measured 5-nm resistivity of each substrate as an exact normalization. The RMSE is calculated in logarithmic effective resistivity. AICc is reported for descriptive comparison with $k$ variable model parameters; it does not incorporate the uncertainty or correlations introduced by reference normalization and nominal thickness.}
\centering\label{tab:comparison}\footnotesize
\begin{tabular}{lrrr}
\toprule
Model & $k$ & RMSE$_{\ln\rho}$ & AICc\\
\midrule
Geometrical $\rs\propto1/d$ & 0 & 0.658 & $-12.55$\\
Excess power $\reff\propto d^{-q}$ & 1 & 0.403 & $-24.95$\\
Unbroken $\exp(A/\sqrt d)$ & 1 & 0.359 & $-28.42$\\
Smooth $\exp(C/\sqrt d)$ & 2 & \textbf{0.159} & $-50.26$\\
Smooth $\exp(B/d)$ & 2 & 0.159 & $-50.17$\\
Percolation-like law & 2 & 0.177 & $-46.87$\\
\bottomrule
\end{tabular}
\end{table}

The numerical comparison is informative in two respects. First, a smooth crossover is needed to describe both the near-constant-resistivity regime and the sharp rise in the thinnest films: its logarithmic RMSE is much smaller than that of a single power law or an unbroken exponential. Second, the smooth $\exp(C/\sqrt d)$ and $\exp(B/d)$ forms are almost indistinguishable over the available thickness interval (Table~\ref{tab:comparison} and Fig.~\ref{fig:diagnostic}(a)). Their AICc values differ by only $0.08$. The data therefore support a strong crossover but do not identify uniquely the inverse-square-root exponent. In the percolation-like fit, the threshold parameter approaches $d_0=0.999\,\mathrm{nm}$, immediately below the smallest sampled thickness; it should not be interpreted as an independently established percolation threshold. Removing the three 1-nm data points also leaves the crossover poorly constrained. A more closely spaced thickness series, with verified film continuity and measured uncertainties, is needed to distinguish the competing laws.

\section{Consequences for Ultrathin-Device Design}
A useful result of Eq.~(\ref{eq:fit}) is that the fitted resistance upturn can be expressed through observables that are independent of the substrate-specific reference resistivity. The first is the resistance penalty relative to simple geometrical scaling. With $R^{\mathrm{geom}}_{\square,s}(d)=R_{\square,s}(\dref)\dref/d$, define
\begin{equation}
 P(d)=\frac{R_{\square,s}(d)}{R^{\mathrm{geom}}_{\square,s}(d)}
 =\exp\!\left\{C[\sfun(x(d))-\sfun(x(\dref))]\right\}.
 \label{eq:penalty}
\end{equation}
By construction, $P(\dref)=1$. A value $P>1$ measures the additional sheet resistance beyond the geometrical $1/d$ increase. For the measured Si/SiO$_2$ film at $1.0\,\mathrm{nm}$, the geometrical extrapolation from $\rs(5\,\mathrm{nm})=855\,\Omega/\square$ is $4275\,\Omega/\square$, whereas the observed sheet resistance is $18518\,\Omega/\square$, giving $P_{\mathrm{exp}}=4.33$. The fitted common crossover gives $P(1\,\mathrm{nm})\simeq4.0$.

The second observable is the local logarithmic thickness exponent
\begin{equation}
 n_{\mathrm{eff}}(d)\equiv-\frac{\mathrm d\ln\rs}{\mathrm d\ln d}
 =1+\frac{C}{2\sqrt d}\,
 \frac{1}{1+\exp[-\beta x(d)]}.
 \label{eq:neff}
\end{equation}
A film with thickness-independent resistivity has $n_{\mathrm{eff}}=1$, whereas the crossover leads to $n_{\mathrm{eff}}>1$. In the fitted MoSi model, $n_{\mathrm{eff}}(1\,\mathrm{nm})\simeq4.05$; at $2.4\,\mathrm{nm}$ the predicted penalty and exponent have fallen to approximately $P=1.02$ and $n_{\mathrm{eff}}=1.14$. More generally, for a small local thickness change at fixed lateral geometry, $\delta\rs/\rs\simeq-n_{\mathrm{eff}}\,\delta d/d$. This provides a direct measure of the sensitivity to thickness nonuniformity. Both $P(d)$ and $n_{\mathrm{eff}}(d)$ are calculated from the fitted transport law; the latter has not yet been measured independently.

The implications for superconducting nanowire detectors require an additional, distinct physical step. In an appropriate dirty-limit description, the low-temperature sheet kinetic inductance can be estimated from $L_k^{\square}(0)\simeq\hbar R_{\square,N}/[\pi\Delta(0)]$, where $R_{\square,N}$ is the relevant normal-state sheet resistance close to the superconducting regime and $\Delta(0)$ is the zero-temperature superconducting gap. Consequently, enhanced normal-state resistance may influence kinetic inductance and electrical response. Nevertheless, the measurements analyzed here were performed at room temperature; they cannot by themselves determine $R_{\square,N}$ near the transition, the thickness-dependent gap, the critical temperature, or detector efficiency. The thickness-sensitivity quantities above are therefore transport predictions, not fitted superconducting-device characteristics.

\section{Discussion and Conclusions}
The reanalysis brings together three different settings in which strong resistance enhancement occurs as a characteristic transverse dimension approaches the nanometer scale: doped Si films, Au nanoconstrictions, and amorphous MoSi layers. In the confinement model for semiconductors, reciprocal-space state counting provides an energy proportional to $d^{-1/2}$, and an additional activated-carrier assumption converts this dependence into an exponential resistivity. In metallic Au and MoSi, on the other hand, quantum transmission, disorder, and structural properties must enter the analysis. The observation of similarly steep thickness trends is therefore a motivation to test the same functional law, rather than to assume the same microscopic origin.

For the published MoSi data, the smooth exponential $\exp(C/\sqrt d)$ reproduces the thickness upturn with shared parameters on three substrates and yields simple measures of the excess sheet resistance and its sensitivity to thickness. Its near-equivalence to a smooth $\exp(B/d)$ crossover is equally significant: the present observations do not determine the power appearing inside the exponential. In particular, the fitted onset $d_{\mathrm c}$ should not be confused with the state-counting threshold $d_q$. The two MoSi preprints also contain overlapping experimental observations, and the behavior at the smallest thickness is sampled at only one nominal point per substrate.

The present contribution is therefore a quantitative test of the proposed \emph{exponential} thickness scaling, $\rho_{\mathrm{eff}}(d)\propto\exp(C/\sqrt d)$, together with directly usable observables for ultrathin-device design. A decisive microscopic assessment calls for additional data between approximately $0.8$ and $2.5\,\mathrm{nm}$, independent thickness and continuity measurements, a controlled analysis of interfacial composition, and temperature-dependent transport sufficient to distinguish confinement, localization, and percolation. Such measurements would determine whether the inverse-square-root exponential represents a robust asymptotic law or an effective description of the experimentally accessible crossover.

\section*{Data and Reproducibility}
The MoSi sheet-resistance values are taken from the published tables of Refs.~\cite{Leha,Zraichenko}. The normalization, fitting interval, and objective function are specified in the text. The historical Si and Au panels are credited in Fig.~\ref{fig:overview}. No new experimental measurements were performed.

\end{document}